\pdfoutput=1
\PassOptionsToPackage{table,dvipsnames}{xcolor}
\documentclass[]{style}
\usepackage{microtype}
\usepackage{amsfonts}
\usepackage{amsmath}
\usepackage{amsthm}
\usepackage{xcolor}
\usepackage{graphicx}     % \includegraphics, \resizebox
\usepackage{booktabs}     % \toprule, \midrule, \bottomrule
\usepackage{tabularx}
\usepackage{longtable}
\usepackage{xltabular}
\usepackage{makecell}
\usepackage{multirow}
\usepackage{wrapfig}
\usepackage{float}
\usepackage{subcaption}
\usepackage{caption}
\usepackage{enumitem}     % itemize options, e.g. [nosep,leftmargin=*]
\usepackage{pifont}       % \ding symbols
\usepackage{url}
\usepackage[most]{tcolorbox} % colored callout boxes
\usepackage{fontawesome5}    % \faIcon{...}
\usepackage{algpseudocode}
\usepackage[linesnumbered,lined,boxed,commentsnumbered,ruled,longend]{algorithm2e}
\usepackage[T1]{fontenc}
\usepackage{xspace}       % \xspace in shorthands

\usepackage{tikz}
\usepackage[edges]{forest}
\usetikzlibrary{
  arrows.meta,
  positioning,
  calc,
  shapes.symbols,
  shapes.geometric,
  shapes.misc
}

\theoremstyle{plain}

\theoremstyle{definition}

\theoremstyle{remark}

\definecolor{themecolor}{HTML}{37D2A6}        % primary accent
\definecolor{themecolor_light}{HTML}{9BE9D3}
\definecolor{themecolor_lighter}{HTML}{CDF4E9}

\newcommand{\ghlink}[1]{\faIcon{github}\,\href{#1}{GitHub}}
\newcommand{\weblink}[1]{\faIcon{globe}\,\href{#1}{Website}}
\newcommand{\sysname}{FrontierScholar\xspace}
\colorlet{bandcolor}{CornflowerBlue!15}      % section-band background

\headerlogos{%
  \raisebox{-0.5\height}{\includegraphics[height=0.80cm]{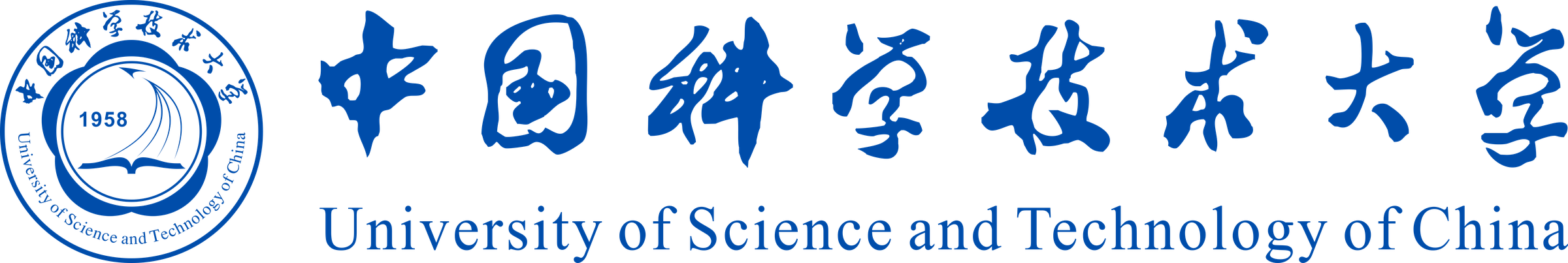}}%
  \hfill
  \raisebox{-0.5\height}{\includegraphics[height=0.76cm]{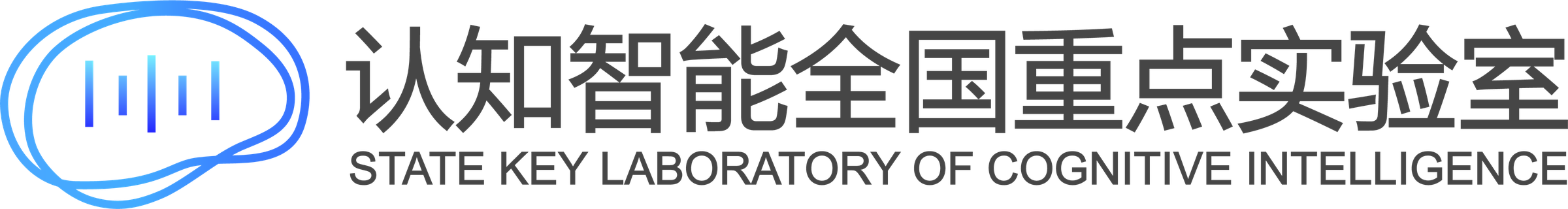}}%
}

\title{FrontierScholar: Mapping Scientific Progress to Navigate Research Frontiers}

\author[1,2]{\hyperref[sec:contributions]{\textcolor{metaaccent}{FrontierScholar Team}}}

\affiliation[1]{University of Science and Technology of China}
\affiliation[2]{State Key Laboratory of Cognitive Intelligence}

\abstract{
Scientific discovery depends on high-quality ideation targeting open knowledge gaps. Yet as literature expands, conventional search over unstructured collections narrows exploration, especially for AI research agents that must repeatedly synthesize fragmented sources within finite context windows. Here we introduce \sysname, a hierarchical literature wiki that shifts agents from paper-centric retrieval to knowledge-centric exploration. Offline, it distills papers into structured pages, organizes them into a multi-level research tree, and synthesizes cross-paper progress and open gaps. Online, agents navigate this hierarchy through a lightweight interface, moving from broad domains to specific research lines and underlying papers. Compared with web search and specialized baselines, \sysname improves paper-search recall, report citation coverage, and the novelty of proposed ideas. Human-validated re-evaluation shows that search benchmarks omit valid papers and that hierarchical navigation recovers relevant literature missed by existing retrieval methods while maintaining high precision. \sysname thus provides a stronger foundation for autonomous scientific discovery.
}

\metadata[\faEnvelope\ Correspondence]{\href{mailto:liandefu@ustc.edu.cn}{liandefu@ustc.edu.cn}}
\metadata[{\raisebox{-0.18ex}{\includegraphics[height=0.95em]{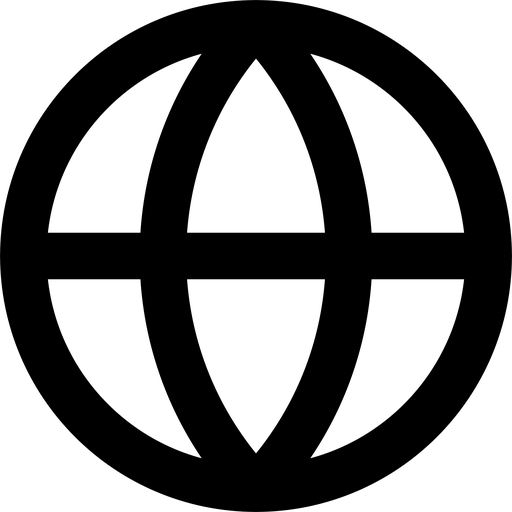}}\ Website}]{\url{https://frontier-scholar.com}}
\metadata[{\raisebox{-0.18ex}{\includegraphics[height=0.95em]{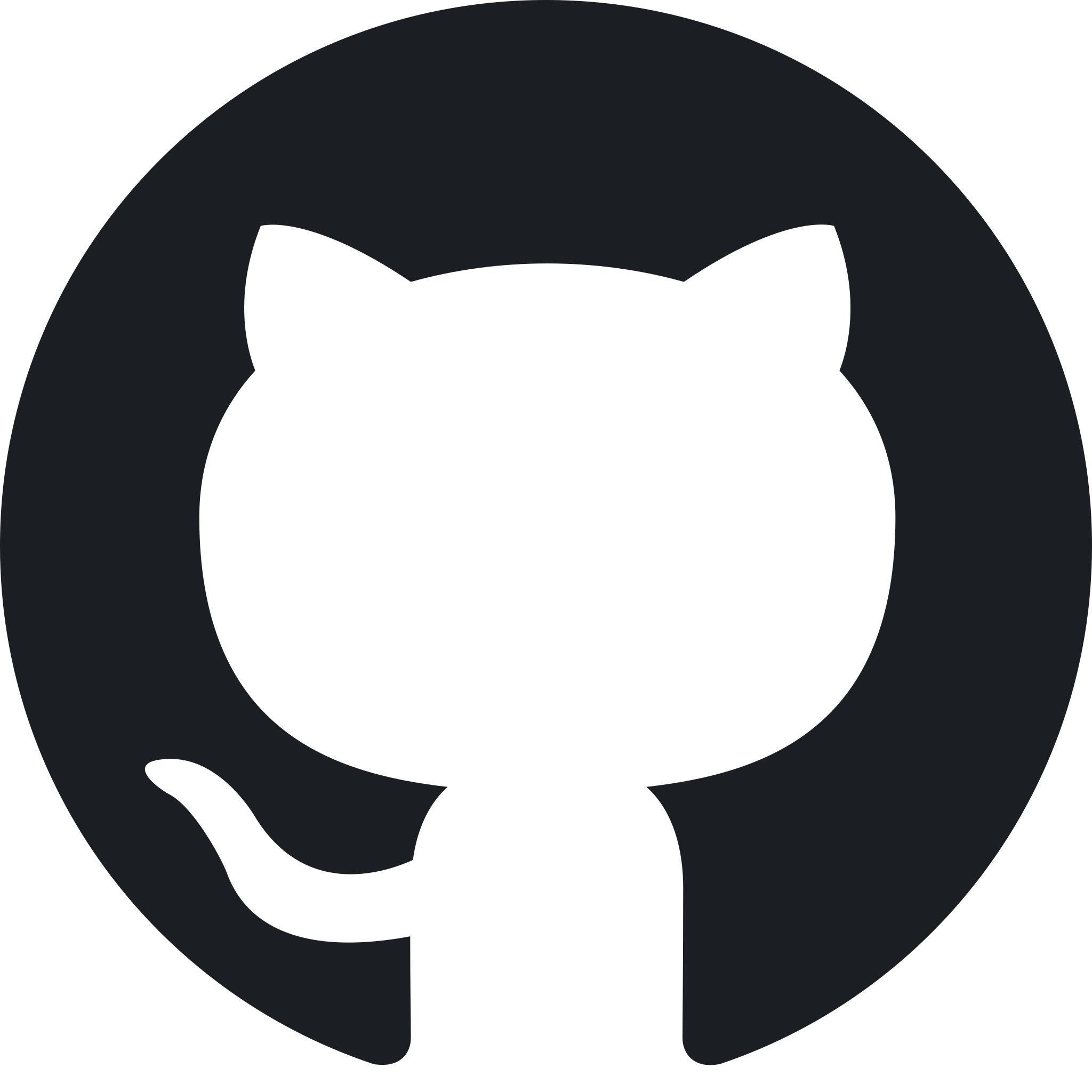}}\ Code}]{\url{https://github.com/FrontierScholar/FrontierScholar}}

\begin{document}

\maketitle

\section{Introduction}

\begin{figure}[t]
\centering
\includegraphics[width=\linewidth]{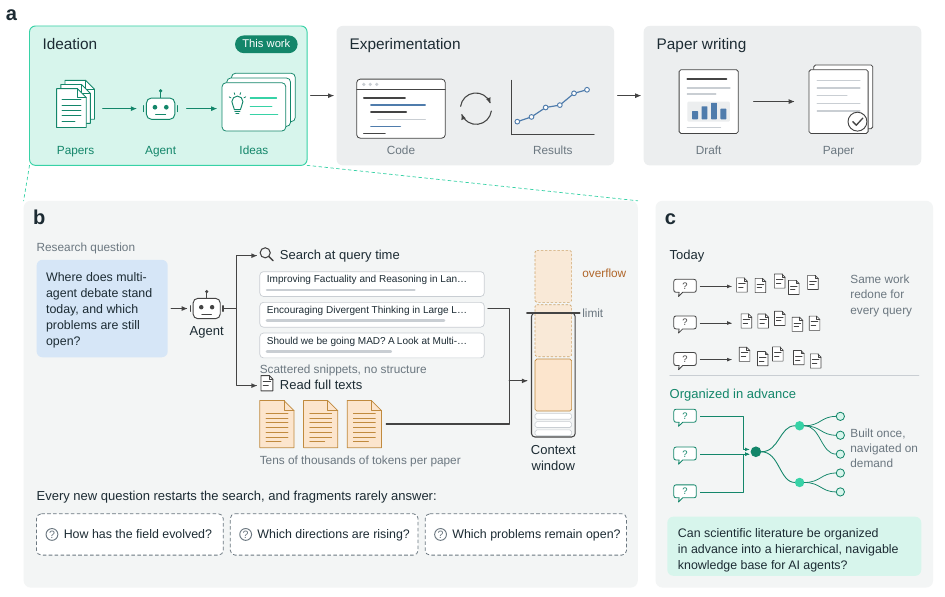}
\caption{\textbf{Pre-organizing scientific literature addresses the literature bottleneck underlying ideation.}
\textbf{a}, Three-stage autonomous research workflow, highlighting ideation as the upstream foundation.
\textbf{b}, Conventional retrieval forces agents to piece together fragmented snippets and long PDFs within a finite context window, obscuring field evolution, rising directions, and open problems.
\textbf{c}, Organizing literature once into a structured hierarchy replaces repeated per-query reconstruction with on-demand navigation.}
\label{fig:motivation}
\end{figure}

AI agents are increasingly deployed across scientific research workflows, from end-to-end systems spanning ideation, experimentation, and paper writing (Fig.~\ref{fig:motivation}a)~\citep{lu2024ai,schmidgall2025agent,yamada2025ai,tang2026ai,mitchener2025kosmos} to AI co-scientists focused on hypothesis generation~\citep{gottweis2026accelerating}. At the execution stage, once a task objective and an executable evaluator are specified, coding and experimental agents can run closed-loop cycles of code modification, testing, and optimization~\citep{novikov2025alphaevolve,karpathy2026autoresearch}. As experimental execution becomes easier to automate, upstream ideation sets the ceiling on scientific impact. Running automated experiments on a solved or incremental question yields little progress, so selecting a worthwhile problem and formulating grounded hypotheses determine the value of every downstream stage.

Formulating such hypotheses depends on systematic review and understanding of prior literature. Human scientists rarely arrive at strong ideas by searching from scratch on every question. Through sustained reading, they build a structured view of a field across both landmark works and long-tail studies, capturing major advances and the open knowledge gaps that drive scientific progress~\citep{kedrick2026knowledge}. Yet as publication volumes expand rapidly, even domain experts struggle to keep pace, and existing search tools tend to narrow discovery toward prominent works while missing relevant, often initially under-cited studies~\citep{evans2008electronic,chu2021slowed,kedrick2026knowledge}. Current research agents face this barrier even more acutely because they lack an analogous persistent knowledge structure. Most systems instead rely on conventional retrieval over unstructured literature collections, spanning web search, full-text PDF reading, academic search agents~\citep{he2025pasa}, retrieval-augmented synthesis pipelines~\citep{skarlinski2024language,asai2026openscholar}, and structured paper interfaces~\citep{qian2026deepxiv}. Even systems backed by citation graphs or flat idea stores~\citep{baek2025researchagent,liu2026ideascientist} do not organize the literature into an explicit hierarchy that reflects how research areas relate and evolve. Without such a persistent hierarchy, agents must repeatedly assemble domain context from fragmented snippets and lengthy full texts inside a finite context window (Fig.~\ref{fig:motivation}b). Consequently, they struggle to trace how a subfield evolved, which directions are rising, and which gaps remain open, while retrieval over flat collections routinely misses relevant long-tail work phrased differently or situated in adjacent areas. Together, these limitations raise a central question: can scientific literature be organized once into a hierarchical, navigable knowledge base for AI agents, replacing repeated per-query synthesis with on-demand navigation (Fig.~\ref{fig:motivation}c)?

To answer this question, we introduce \sysname, a hierarchical literature wiki built for AI agents that shifts literature workflows from paper-centric retrieval to knowledge-centric exploration. Its design draws on evidence from cognitive science and neuroscience showing that human knowledge is organized into hierarchical abstractions, conceptual schemas, and navigable relational maps rather than flat collections of isolated facts~\citep{tenenbaum2011grow,constantinescu2016organizing,ralph2017neural}. Such preexisting structure supports coarse-to-fine retrieval, cross-instance abstraction, and rapid integration of newly arriving information~\citep{tse2007schemas,ralph2017neural}. Translating these principles to machine navigation rather than human browsing, \sysname structures scientific literature across both paper and field levels. For each paper, the full text is distilled into structured pages covering \texttt{Problem}, \texttt{Method}, \texttt{Evaluation}, and optional \texttt{Mechanism}, reducing full-text reading overhead. The author-written abstract is preserved verbatim and labeled separately from synthesized text to keep source verification intact. To capture how research areas relate, \sysname organizes papers into a three-level research tree of domains, topics, and subtopics. Every paper is independently routed to one primary subtopic and any relevant secondary subtopics, so cross-cutting and long-tail studies remain reachable across branches rather than hidden under a single label. Within each subtopic, member papers are consolidated into cross-paper synthesis pages alongside a dedicated \texttt{Frontier} page that tracks chronological evolution, rising approaches, and open knowledge gaps with explicit links to supporting papers.

Building on this hierarchical knowledge base, we design an agent-native, read-only service exposed through the \texttt{fs} command-line interface. When tackling a research question, agents invoke \texttt{fs} to search, inspect, and traverse the wiki. Because synthesis is performed offline, \sysname serves pre-built pages without on-the-fly model calls while enforcing strict output budgets with upfront token estimates. With this design, agents move directly from high-level domain structure to landmark works, long-tail studies, and open gaps within a bounded context window, rather than piecing together a field from scratch on every query.

Using this framework, we construct the first release of \sysname, covering more than one million computer science papers. These papers are organized into 20 domains, over 1,500 topics, and nearly 20,000 subtopics, totaling more than 1.2 million pages. As new research is published, daily routing and weekly localized updates keep the hierarchy up to date without rebuilding the tree from scratch. Although this first release focuses on computer science, the same representation and construction pipeline is designed to extend to additional scientific disciplines.

To test whether this structured knowledge base improves literature-driven research workflows, we conduct a controlled comparison in which the same coding agent operates with \sysname without external network access or under a baseline setting using web search and page fetching. Both configurations are evaluated alongside three specialized baseline systems across three core scenarios spanning four public benchmarks: paper search~\citep{xiong2026autoresearchbench,he2025pasa}, report generation~\citep{asai2026openscholar}, and idea proposal~\citep{liu2026ideascientist}. Equipping the agent with \sysname achieves the strongest results across all benchmarks. The largest gains occur in paper search, where \sysname increases recall by 21\%--25\% relative to the web-search baseline. To judge candidates outside the static ground truth, we perform human-validated re-evaluation using three frontier language models, reaching 96.7\% majority agreement with 11 human annotators, and confirm that existing search benchmarks omit many valid papers. After accounting for valid unannotated papers, \sysname achieves 70.8\%--76.8\% precision and the highest intersection over union (IoU) across all systems on both benchmarks. These findings show that hierarchical navigation recovers relevant long-tail literature missed by existing retrieval workflows. In report generation, \sysname raises citation recall while matching overall report quality. For idea proposal, it achieves the highest overall score, with a 2.1-point gain in novelty over the web-search baseline. Analysis of the agent's search trajectories further reveals that structured navigation surfaces relevant literature much earlier and shifts the primary bottleneck of research agents from retrieval to exploration and candidate selection.

Together, these results demonstrate that pre-organizing scientific literature into a hierarchical, navigable knowledge base directly addresses the literature bottleneck in autonomous research. By replacing repeated per-query reconstruction with structured, budget-aware navigation, \sysname broadens discovery beyond prominent works, strengthens verifiable grounding, and improves idea novelty under the same reasoning model. More broadly, turning flat document collections into persistent, navigable knowledge infrastructure provides a reusable foundation for autonomous scientific discovery.

\section{Results}

\subsection{Overview of \sysname}

\sysname comprises a pre-built hierarchical literature wiki (Fig.~\ref{fig:outline}) paired with a read-only retrieval service and command-line interface designed for agent context limits (Fig.~\ref{fig:interface}). All analyses and benchmarks in this study evaluate the initial public snapshot, which covers 1,010,103 computer science papers first released up to October 9, 2026. The snapshot organizes these papers into 20 domains, 1,593 topics, and 19,361 subtopics, totaling 1,236,921 Markdown pages across paper pages, subtopic syntheses, \texttt{Frontier} pages, and directory indexes.

\subsubsection{Knowledge Base Construction}

\begin{figure}[t]
\centering
\includegraphics[width=\linewidth]{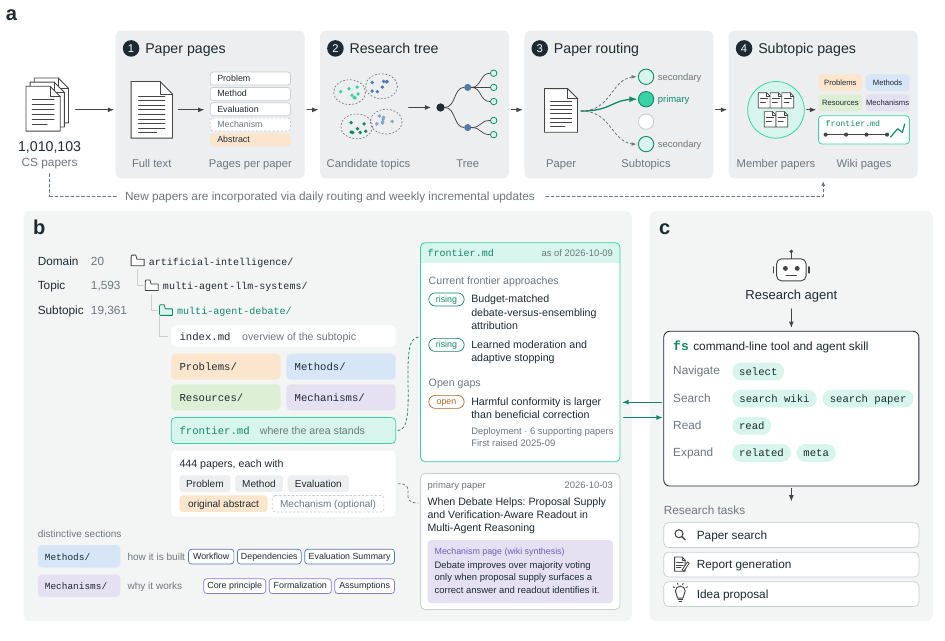}
\caption{\textbf{Construction and structure of \sysname.}
\textbf{a}, Four-stage offline construction pipeline (paper pages, research tree, primary and secondary routing, and subtopic plus frontier synthesis), extended through daily routing and weekly incremental updates (dashed line).
\textbf{b}, Hierarchical wiki layout illustrated with excerpts from the \texttt{multi-agent-debate} subtopic (444 papers as of October 9, 2026), showing its \texttt{frontier.md} synthesis, a primary paper excerpt, and the distinctive sections separating \texttt{Methods/} (how it is built) from \texttt{Mechanisms/} (why it works).
\textbf{c}, Six \texttt{fs} commands grouped by role supporting paper search, report generation, and idea proposal.}
\label{fig:outline}
\end{figure}

The \sysname knowledge base is built in four offline stages (Fig.~\ref{fig:outline}a; algorithmic details in \hyperref[sec:method]{Methods}). Starting from parsed full texts, a language model distills each paper into structured pages covering \texttt{Problem}, \texttt{Method}, \texttt{Evaluation}, and optional \texttt{Mechanism}, while keeping the author-written abstract verbatim. Papers are then embedded, grouped into reading batches, and clustered hierarchically with iterative model refinement to form domains, topics, and subtopics. Once the tree is finalized, each paper is routed independently to one primary subtopic and any relevant secondary subtopics, with blind pairwise adjudication resolving disagreements with initial clustering. Within each subtopic, member papers are synthesized into structured \texttt{Problems}, \texttt{Methods}, \texttt{Resources}, and \texttt{Mechanisms} pages, alongside a \texttt{Frontier} page tracking chronological evolution, rising approaches, and open gaps with explicit links to supporting papers (Fig.~\ref{fig:outline}b).

Separating \texttt{Mechanisms} from \texttt{Methods} and \texttt{Evaluation} isolates explanatory principles, formalizations, and underlying assumptions across papers rather than tying them to individual implementations (Fig.~\ref{fig:outline}b, bottom). In the initial snapshot, 30.0\% of papers include a \texttt{Mechanism} page and 39.2\% of subtopics synthesize \texttt{Mechanisms} pages.

To stay up to date without rebuilding the tree, \sysname incorporates newly released papers through daily routing and weekly localized updates (Fig.~\ref{fig:outline}a, dashed line). Unmatched papers accumulate in candidate pools to form new topics or subtopics, while active branches adjust locally via splitting and drift-based merging (\hyperref[sec:incremental_updates]{Methods, Incremental Updates}).

\subsubsection{Service and Interface Design}

\sysname exposes this knowledge base through a three-layer architecture comprising a data and index layer, a service layer, and an application layer (Fig.~\ref{fig:interface}a; \hyperref[sec:architecture]{Methods, System Architecture}). Versioned wiki files and search indexes are served through a read-only, rate-limited HTTP API and accessed via the \texttt{fs} CLI, an accompanying usage skill, and a web portal. Agents interact with the service through six \texttt{fs} commands organized around navigation, search, reading, and expansion (Fig.~\ref{fig:outline}c). For navigation, \texttt{select} traverses the hierarchy level by level. For search, \texttt{search wiki} queries directory indexes, subtopic pages, benchmarks, and filterable frontier records, whereas \texttt{search paper} combines keyword matching with publication-date cutoffs, subtopic constraints, and cluster neighbors. For targeted reading, \texttt{read} inspects directories, page sections, metadata, and verbatim abstracts. Finally, for set expansion and enrichment, \texttt{related} surfaces papers linked through shared \texttt{Problems}, \texttt{Methods}, \texttt{Resources}, or \texttt{Mechanisms} clusters, while \texttt{meta} batch-queries titles, dates, and placements.

Every \texttt{fs} response is shaped around agent context limits and source verifiability (Fig.~\ref{fig:interface}b). Directory listings report approximate token counts per page, and long pages can be loaded one section at a time so an agent can weigh reading cost upfront. Because all wiki content is pre-built offline, the service answers queries directly without on-the-fly language model calls. List responses apply deterministic sorting, stateless offset pagination with executable \texttt{next} command hints, and strict character budgets that truncate only at whole-item boundaries. Throughout the API, synthesized wiki pages and verbatim abstracts carry explicit \texttt{synthesis} and \texttt{original} labels so agents distinguish derived summaries from author claims.

\subsubsection{Usage Example}

\begin{figure}[t]
\centering
\includegraphics[width=0.95\linewidth]{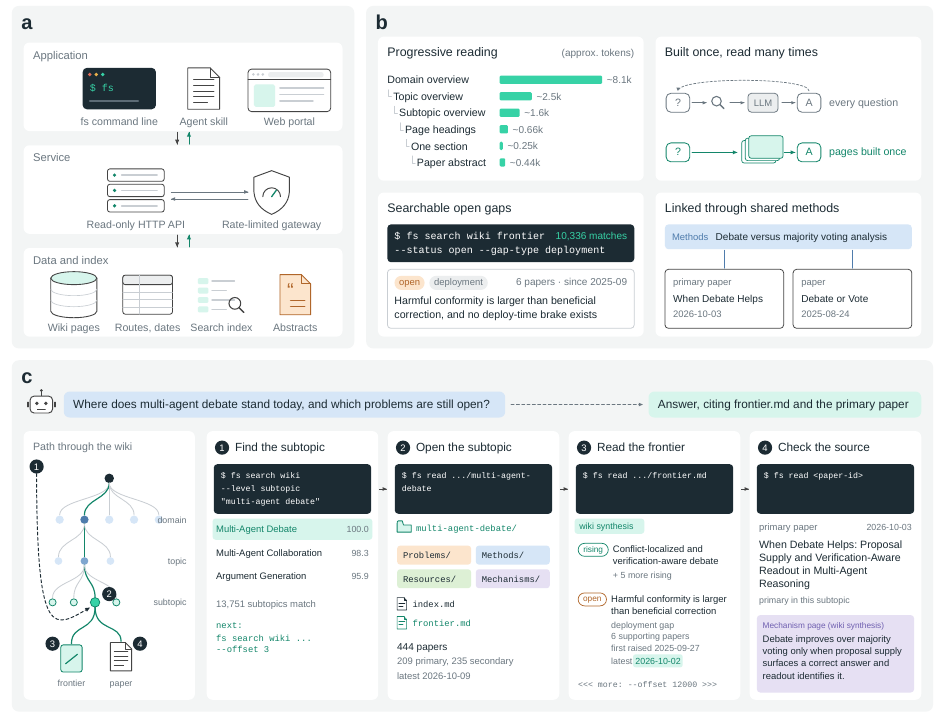}
\caption{\textbf{System architecture, agent interface, and usage example.}
\textbf{a}, Three-layer architecture comprising the data and index layer, the read-only HTTP service layer, and the application layer (\texttt{fs} CLI, agent skill, and web portal).
\textbf{b}, Agent-native interface properties: progressive reading with upfront token estimates, zero-LLM query serving over pre-built pages, filterable open-gap records, and cross-paper linking via shared concept clusters.
\textbf{c}, Four-command session answering a question on \texttt{multi-agent-debate}, showing the wiki traversal path (left) and trimmed \texttt{fs} outputs (right).}
\label{fig:interface}
\end{figure}

To illustrate how the knowledge base and \texttt{fs} interface work together in practice, we trace a four-command session answering the question \emph{``Where does multi-agent debate stand today, and which problems are still open?''} (Fig.~\ref{fig:interface}c). (1)~The agent first locates the relevant branch by running \texttt{fs search wiki -{}-level subtopic "multi-agent debate"}, which returns \texttt{artificial-intelligence/multi-agent-llm-systems/multi-agent-debate} as the top match alongside ranked neighboring subtopics and an explicit \texttt{next} pagination command. (2)~It next inspects the subtopic layout with \texttt{fs read .../multi-agent-debate}, revealing 444 member papers up to October 9, 2026, comprising 209 primary and 235 secondary placements organized across \texttt{index.md}, \texttt{frontier.md}, and the four facet folders \texttt{Problems/}, \texttt{Methods/}, \texttt{Resources/}, and \texttt{Mechanisms/}. (3)~Reading the frontier page via \texttt{fs read .../frontier.md} returns a \texttt{wiki synthesis} view with an offset cursor for paged continuation. The page lists six rising approaches, including \emph{conflict-localized and verification-aware debate}, alongside open gaps such as the deployment gap \emph{harmful conformity is larger than beneficial correction}, first raised in September 2025 and supported by six papers through October 2026. (4)~Finally, calling \texttt{fs read} on the October 2026 supporting primary paper \emph{When Debate Helps: Proposal Supply and Verification-Aware Readout in Multi-Agent Reasoning} retrieves its metadata, structured pages, and verbatim abstract: the \texttt{Mechanism} page summarizes why debate outperforms majority voting only when proposal supply surfaces a correct answer and readout identifies it, while the original abstract supports primary-source verification.

\subsection{Evaluation Across Research Workflows}

\begin{figure}[tbp]
\centering
\includegraphics[width=0.90\linewidth]{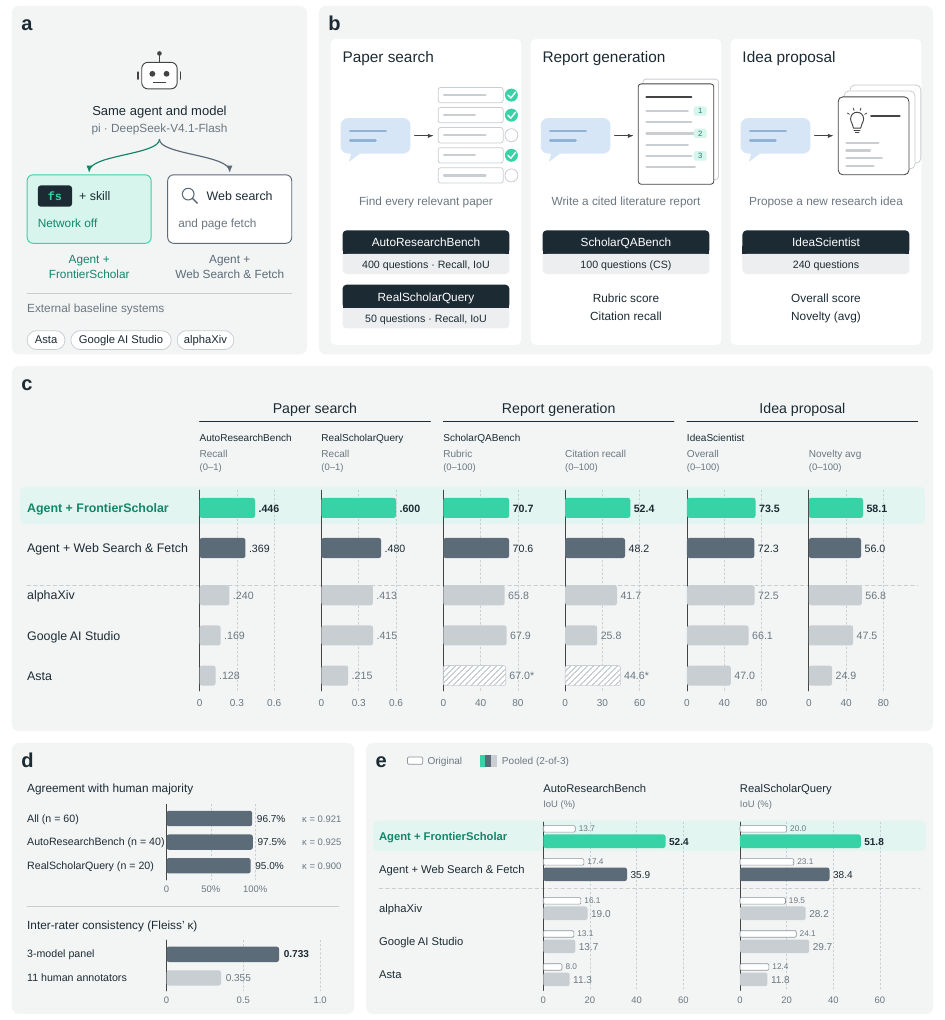}
\caption{\textbf{Benchmark setup and evaluation results.}
\textbf{a}, Controlled comparison of the same coding agent using \texttt{fs} (network disabled) versus a web-search and page-fetching baseline, alongside three external baseline systems.
\textbf{b}, Three research workflows and four public benchmarks with their reported metrics.
\textbf{c}, Performance across six metrics (each axis starts at zero). $^{\ast}$Asta failed on 63 of 100 ScholarQABench questions; hatched bars reflect the remaining 37.
\textbf{d}, Calibration of the three-model panel (2-of-3 consensus) against 11 human annotators on 60 unannotated candidates (58 of 60 agree; Cohen's $\kappa$ at right) and inter-rater Fleiss' $\kappa$.
\textbf{e}, Macro-averaged paper-search IoU under original versus shared pooled 2-of-3 ground truth across 400 AutoResearchBench (15,283 candidates judged) and 50 RealScholarQuery (2,469 candidates judged) questions.}
\label{fig:results}
\end{figure}

We evaluate \sysname across three research workflows spanning four public benchmarks: paper search, report generation, and idea proposal (Fig.~\ref{fig:results}a,b; Extended Data Table~\ref{tab:main_results}). To isolate the contribution of the knowledge base from the underlying agent, we run a controlled comparison using the same coding agent, \texttt{pi}~\citep{pi_agent} powered by DeepSeek-V4.1-Flash\footnote{Full model version: \texttt{DeepSeek-V4.1-Flash-1017}.}~\citep{xu2026deepseek} at high reasoning effort. Under this shared setup, \textbf{Agent + \sysname} relies solely on the \texttt{fs} CLI and accompanying skill with external network access disabled, whereas the web-search baseline, \textbf{Agent + Web Search \& Fetch}, accesses the web through DeepSeek's Search and Fetch API~\citep{deepseeksearch}. Alongside this controlled pair, we benchmark three external baseline systems: Google AI Studio running Gemini-3.8-Flash~\citep{google2026gemini38flash}, alphaXiv~\citep{alphaxiv} running DeepSeek-V4.1-Flash\footnote{alphaXiv does not specify the exact model version of its DeepSeek-V4.1-Flash backend.}, and Asta~\citep{asta}. All evaluations run inside isolated containers.

\subsubsection{Paper Search}

Paper-search performance is evaluated by recall on a 0--1 scale across 400 questions from the AutoResearchBench Wide Research subset~\citep{xiong2026autoresearchbench} and 50 questions from RealScholarQuery~\citep{he2025pasa}, enforcing each query's publication-date cutoff during both retrieval and post-hoc evaluation. \textbf{Agent + \sysname} reaches 0.446 recall on AutoResearchBench and 0.600 on RealScholarQuery, compared with 0.369 and 0.480 for \textbf{Agent + Web Search \& Fetch} (Fig.~\ref{fig:results}c). This corresponds to relative recall gains of 20.9\% on AutoResearchBench and 24.9\% on RealScholarQuery under the same coding agent. By comparison, the three external baseline systems score between 0.128 and 0.240 on AutoResearchBench and between 0.215 and 0.415 on RealScholarQuery.

Because existing search benchmarks can omit valid long-tail literature, matching against original ground truth cannot separate false positives from valid unannotated retrievals. \textbf{Agent + \sysname} returns roughly twice as many papers per query as \textbf{Agent + Web Search \& Fetch}, averaging 30.7 versus 15.2 papers on AutoResearchBench and 43.0 versus 20.4 on RealScholarQuery, which lowers apparent precision against the original ground truth to 17.5\% and 24.0\%. To judge unannotated candidates independently of \sysname, we run a two-stage re-evaluation pipeline over parsed full-text sections~\citep{qian2026deepxiv} using three frontier language models: Claude-Opus-5.5~\citep{anthropic2026claudeopus55}, Gemini-4-Neon~\citep{google2026gemini4neon}, and GPT-6.2-Sol~\citep{openai2026gpt62sol}. Full protocol details are provided in \hyperref[sec:eval_protocols]{Methods, Evaluation Protocols}. Calibrated against 11 human annotators on 60 unannotated candidates, 2-of-3 model consensus matches human majority agreement on 58 of 60 papers, reaching 96.7\% agreement with Cohen's $\kappa = 0.921$ (Fig.~\ref{fig:results}d). Inter-model consistency reaches a Fleiss' $\kappa$ of 0.733, exceeding inter-annotator agreement across the 11 human experts at 0.355.

Applying this calibrated panel to all unannotated candidates across the five systems covers 15,283 unique candidates on AutoResearchBench and 2,469 on RealScholarQuery, with three-model unanimous agreement of 76.8\% and 81.6\%. To evaluate every system against a shared denominator, we construct a pooled ground truth per query combining the original ground truth with the union of 2-of-3 validated candidates across all five systems, adding 11,424 papers on AutoResearchBench and 1,523 on RealScholarQuery. Against this shared ground truth, we evaluate macro-averaged intersection over union ($\mathrm{IoU} = |P \cap G| / |P \cup G|$) as the primary metric alongside precision, recall, and F1 (Fig.~\ref{fig:results}e; Extended Data Table~\ref{tab:rejudge}). Accounting for valid unannotated papers reverses the IoU ranking on both benchmarks, turning an apparent deficit into a wide lead. On AutoResearchBench, \textbf{Agent + \sysname} achieves 76.8\% precision and 63.4\% pooled recall, lifting its IoU from 13.7\% to 52.4\% to surpass \textbf{Agent + Web Search \& Fetch} at 35.9\% by 16.5 percentage points and all external baseline systems at 11.3\%--19.0\%. On RealScholarQuery, it reaches 70.8\% precision and 69.8\% pooled recall, lifting IoU from 20.0\% to 51.8\% and outperforming the web-search baseline at 38.4\% by 13.4 percentage points as well as all external baselines at 11.8\%--29.7\%. This advantage persists under unanimous 3-of-3 voting, with IoU margins of 11.2 percentage points on AutoResearchBench and 10.4 percentage points on RealScholarQuery. The wider margin on AutoResearchBench reflects its longer, multi-constraint queries, where hierarchical navigation recovers more valid long-tail literature than web search.

\subsubsection{Report Generation}

On the 100 computer science questions of ScholarQABench~\citep{asai2026openscholar}, we measure LLM-judged rubric score and citation recall on a 0--100 scale (Fig.~\ref{fig:results}c; Extended Data Table~\ref{tab:main_results}). On rubric quality, \textbf{Agent + \sysname} scores 70.7, matching \textbf{Agent + Web Search \& Fetch} at 70.6, and both configurations outperform the three external baseline systems, which score between 65.8 and 67.9\footnote{Asta failed on 63 of the 100 ScholarQABench questions; its reported rubric and citation recall scores reflect the remaining 37 completed questions.}. A larger separation appears in citation recall, where \textbf{Agent + \sysname} reaches 52.4, exceeding the web-search baseline at 48.2 by 4.2 points and the external baseline systems, which range from 25.8 to 44.6. This pattern is consistent with the design of the wiki: hierarchical subtopic organization with explicit paper links improves citation grounding, whereas overall report quality remains closely tied to the shared underlying agent.

\subsubsection{Idea Proposal}

Ideation performance is assessed on 240 questions from IdeaScientist~\citep{liu2026ideascientist}, which reports an overall score combining novelty and quality alongside an average novelty score on a 0--100 scale (Fig.~\ref{fig:results}c; Extended Data Table~\ref{tab:main_results}). To prevent data leakage, every query passes through a filtering proxy that strips the target source paper from tool outputs. \textbf{Agent + \sysname} achieves the highest overall score at 73.5, surpassing the web-search baseline at 72.3 by 1.2 points, the strongest external baseline alphaXiv at 72.5, and the remaining baseline systems at 47.0 to 66.1. The gain is more pronounced on novelty, where \textbf{Agent + \sysname} reaches 58.1, exceeding the web-search baseline at 56.0 by 2.1 points, alphaXiv at 56.8, and the remaining baseline systems at 24.9 to 47.5. This advantage in novelty is consistent with exposing explicit open gaps, rising approaches, and underlying mechanisms across subtopic and \texttt{Frontier} pages rather than relying on ad hoc snippets.

\subsection{Trajectory Analysis}

\begin{figure}[tbp]
\centering
\includegraphics[width=0.92\linewidth]{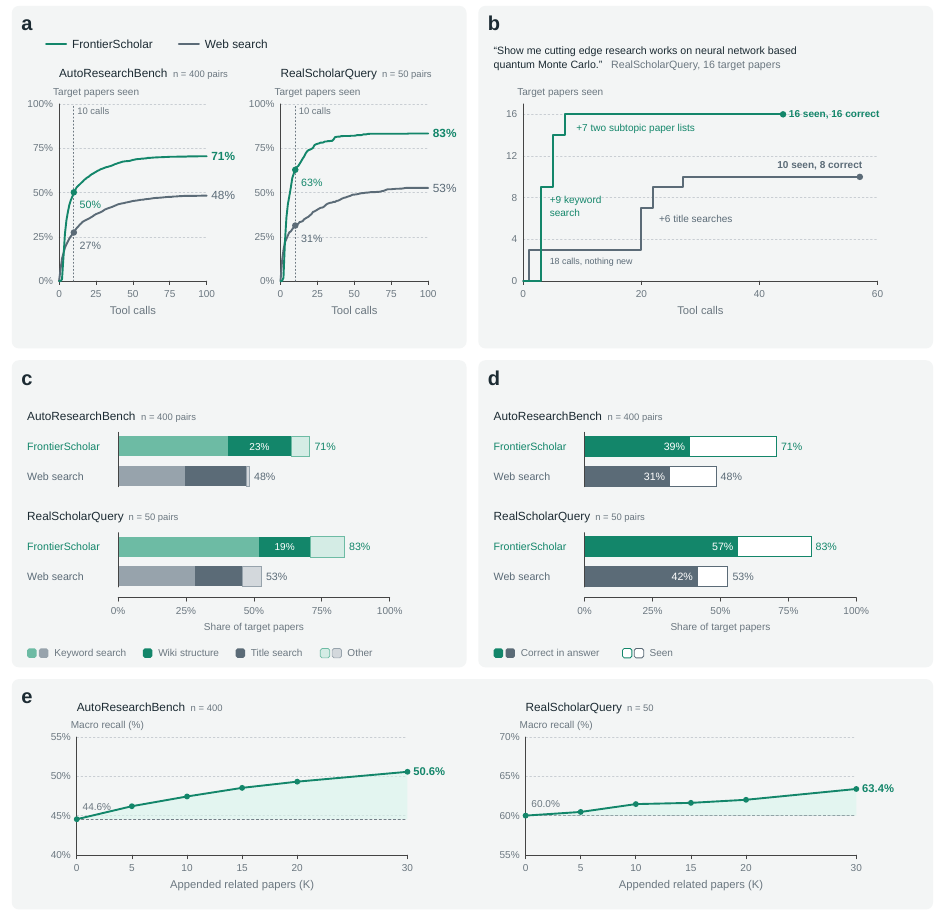}
\caption{\textbf{Call-by-call analysis of paired paper-search trajectories.}
\textbf{a}, Share of target papers surfaced by tool-call count across 400 paired AutoResearchBench questions and 50 paired RealScholarQuery questions, with end-of-run totals at right.
\textbf{b}, One paired RealScholarQuery question (16 target papers). \sysname surfaces all 16 targets within 7 calls (9 via keyword search, 7 via two subtopic lists), whereas web search stalls for 18 calls on pages lacking paper identifiers before subsequent title and topic searches reach 10 seen targets.
\textbf{c}, Call type in which each target paper first appeared, shown separately for the two benchmarks. Wiki structure covers subtopic lists, \texttt{Methods} and \texttt{Problems} pages, and related-paper lookups; Other covers the remaining \texttt{fs} calls and page fetches.
\textbf{d}, Target papers seen during the run (outline) versus correct in the final answer (filled), as shares of all targets. A target paper counts as seen once its identifier appears in any tool output; shares are pooled over all target papers (unlike per-question averages in Fig.~\ref{fig:results}).
\textbf{e}, Macro-averaged recall on original ground truth after deterministic one-hop \texttt{fs related} expansion appending up to $K=30$ papers (exact values in Extended Data Table~\ref{tab:related_expansion}).}
\label{fig:trajectories}
\end{figure}

To understand where the paper-search gains originate, we compare paired trajectories of \textbf{Agent + \sysname} and \textbf{Agent + Web Search \& Fetch} across 400 AutoResearchBench questions and 50 RealScholarQuery questions (Fig.~\ref{fig:trajectories}). Because the agent, model, and prompt are identical, behavioral differences reflect the retrieval interface. With \sysname, ground-truth target papers appear in tool outputs earlier and reach higher cumulative coverage. After ten tool calls, the agent has seen 50\% of target papers on AutoResearchBench and 63\% on RealScholarQuery, compared with 27\% and 31\% under web search. By the end of each run, cumulative coverage reaches 71\% and 83\%, versus 48\% and 53\% with web search (Fig.~\ref{fig:trajectories}a). Both configurations issue roughly 50 to 60 calls per question, so the gap reflects structured yield per call. Each \sysname call returns tens of candidate records with identifiers, dates, and subtopics, whereas web snippets and listing pages frequently omit standardized identifiers, forcing the web agent to run follow-up title searches and open pages one by one for verification (Fig.~\ref{fig:trajectories}b).

Beyond keyword search, the wiki hierarchy provides a second route to relevant literature. Within \sysname, 23\% of target papers on AutoResearchBench and 19\% on RealScholarQuery first appear through wiki structure rather than keyword search, including subtopic paper lists, \texttt{Methods} or \texttt{Problems} pages, and related-paper lookups (Fig.~\ref{fig:trajectories}c). Browsing the papers filed under a subtopic recovers relevant work regardless of title phrasing. In one AutoResearchBench question on biological foundation models, six of the seven target papers were first reached this way.

Even with this higher retrieval coverage, paired trajectories expose two remaining bottlenecks. First, candidate selection accounts for most remaining losses. Pooled across all target papers\footnote{Trajectory shares in Fig.~\ref{fig:trajectories} are micro-averaged across all target papers, in contrast to the per-question macro averages in Fig.~\ref{fig:results}.}, \textbf{Agent + \sysname} retains 55\% of seen targets in the final answer on AutoResearchBench and 68\% on RealScholarQuery, compared with 65\% and 79\% under web search. Because \sysname surfaces far more targets initially, these retention rates still translate into higher final micro-averaged recall of 39\% versus 31\% on AutoResearchBench and 57\% versus 42\% on RealScholarQuery (Fig.~\ref{fig:trajectories}d).

Second, exploration remains narrow relative to query scope: complex questions typically span 5 to 13 subtopics, yet current coding agents default to keyword search and open only a few subtopics per query. Offline measurements on the 50 RealScholarQuery questions quantify the headroom from combining multiple navigation routes. At a budget of ten subtopics per route, top-down navigation with \texttt{select}, bottom-up mapping from \texttt{search paper} hits to primary subtopics, and \texttt{search wiki} individually cover 38.7\%, 36.8\%, and 20.1\% of target papers. Taking the union across all three routes yields an average of 25.2 distinct subtopics per query and raises paper coverage to 52.8\%, showing low overlap and strong complementarity across navigation modes.

Cross-paper wiki links offer an additional source of unexploited recall. To test whether shared concept clusters recover relevant papers missed after a full agent search, we run a single deterministic \texttt{fs related} expansion from the final paper set returned by \textbf{Agent + \sysname} on each question, applying identical publication-date cutoffs and evaluating strictly against original benchmark ground truth. Appending up to $K=30$ related papers ranked by shared concept-cluster count and cluster specificity, as detailed in \hyperref[sec:eval_protocols]{Methods, Evaluation Protocols}, raises macro recall on both benchmarks (Fig.~\ref{fig:trajectories}e; Extended Data Table~\ref{tab:related_expansion}). On AutoResearchBench, recall rises from 44.6\% to 50.6\%, a gain of 6.0 percentage points that recovers 213 additional ground-truth papers across 35.0\% of questions. On RealScholarQuery, recall increases from 60.0\% to 63.4\%, adding 3.4 percentage points and 32 ground-truth papers across 34.0\% of questions. Because this step appends candidates without reranking, it is suited for high-recall candidate expansion paired with downstream filtering.

\section{Discussion}

\sysname demonstrates an alternative paradigm for literature-driven autonomous research, shifting agents from paper-centric retrieval to knowledge-centric exploration. Rather than forcing every agent session to reconstruct domain context from fragmented snippets and lengthy full texts, \sysname organizes scientific literature once into a persistent, hierarchical knowledge base served through an agent-native interface across tasks. Across our benchmarks, this pre-organized structure yields its strongest gains where tasks require broad coverage, cross-branch discovery, and verifiable grounding, including paper search and report citation recall. By guiding agents along explicit hierarchies and cross-paper concept clusters, \sysname counteracts the narrowing bias of conventional search~\citep{evans2008electronic,chu2021slowed} and surfaces both under-cited long-tail literature and explicit open knowledge gaps~\citep{kedrick2026knowledge}. In downstream ideation, this grounding concentrates improvements in novelty, exceeding the web-search baseline by 2.1 points, whereas overall rubric scores on long-form reports closely track the shared underlying agent. Structured domain knowledge therefore complements rather than replaces stronger reasoning models.

Human-validated re-evaluation under a shared pooled ground truth points to a broader methodological lesson for evaluating literature-discovery systems. Static search benchmarks inevitably omit many valid long-tail papers, causing fixed ground-truth metrics to penalize systems that retrieve broadly across branches. Once valid unannotated candidates are accounted for, \sysname exceeds 70\% precision and leads pooled IoU on both benchmarks by more than 13 percentage points over the web-search baseline. Assessing autonomous research agents therefore requires evaluation protocols that recognize valid literature beyond fixed answer sets, rather than rewarding only convergence on already-prominent works.

Beyond aggregate scores, paired trajectory analysis reveals a shift in what limits autonomous research agents. Once a pre-organized wiki removes early retrieval blind spots and surfaces half or more of target papers within the first ten tool calls, performance becomes governed by multi-branch exploration and candidate selection. Even over an unchanged knowledge base, current coding agents leave measurable headroom unrealized: they default to keyword queries, inspect only a small fraction of relevant subtopics, and drop 32\%--45\% of already-seen target papers before producing a final answer. Both our offline union across navigation routes and deterministic one-hop expansion via \texttt{fs related} confirm that the wiki already encodes cross-branch and cross-paper connections that current coding agents underuse.

Three scope boundaries characterize the current release. Coverage is presently restricted to computer science, limiting recall on interdisciplinary inquiries that span the physical, life, or clinical sciences. Because paper and subtopic pages are synthesized offline by language models, summaries can compress fine-grained experimental conditions or introduce inaccuracies; although \sysname separates synthesized pages from verbatim abstracts and preserves explicit source links, high-stakes quantitative reasoning still requires consulting primary full texts. Finally, whereas paper-level queries enforce strict publication-date cutoffs, synthesized subtopic and \texttt{Frontier} pages reflect the latest snapshot rather than arbitrary historical states, limiting purely retrospective analyses of past field dynamics.

Taken together, these bottlenecks and scope boundaries point to two complementary directions for future work. Extending the same construction and incremental maintenance pipeline to additional disciplines can broaden the knowledge base beyond computer science, while versioned snapshots could enable retrospective analyses across historical time slices. In parallel, agent workflows built for multi-branch tree exploration, cross-cluster expansion, and calibrated candidate filtering can unlock the structural headroom already present in the wiki. Together, persistent literature knowledge bases and navigation-aware agents shift autonomous research from repeated per-query reconstruction toward cumulative, reusable scientific infrastructure.

\FloatBarrier

\section*{Data Availability}

The wiki is available through a public API at \url{https://frontier-scholar.com}, which can be queried without registration.

\section*{Code Availability}

The \texttt{fs} command-line tool and agent skill are available at \url{https://github.com/FrontierScholar/FrontierScholar} and on PyPI as \texttt{frontier-scholar}.

\phantomsection
\section*{Author Contributions}
\label{sec:contributions}

\noindent\textbf{Core Contributors:} Angqing Jiang$^{\dagger}$, Jianlyu Chen$^{\dagger\ddagger}$, Changxiong Liu, Peisheng Jin, Mengyi Hu, Jingjing Yang, Defu Lian$^{\ast}$.

\noindent\textbf{Contributors:} Rui Tang, Junwei Lan, Longzhang Liu, Yufei Ye, Zhihao Sun, Haoyi Zhao, Ziyu He.

\noindent\textbf{Advisors:} Enhong Chen.

\noindent{\small $^{\dagger}$Co-first authors. \quad $^{\ddagger}$Project lead. \quad $^{\ast}$Corresponding author.}

\section*{Acknowledgments}

We thank the DeepXiv team for DeepXiv-SDK, their open-source agentic data interface for scientific literature.

\bibliographystyle{assets/plainnat}
\bibliography{citation}

\FloatBarrier
\phantomsection
\section*{Methods}
\label{sec:method}

This section describes how \sysname is constructed, updated, served to AI agents, and evaluated. Paper pages are generated using GPT-5.6-Terra~\citep{openai2026gpt56terra}. All subsequent language-model stages use DeepSeek-V4.1-Flash\footnote{Following an official DeepSeek model update during production, both \texttt{DeepSeek-V4.1-Flash} and \texttt{DeepSeek-V4.1-Flash-1017} were used across wiki construction and incremental updates.}~\citep{xu2026deepseek}, including research tree construction, paper routing, subtopic synthesis, frontier synthesis, and incremental updates.

\subsection*{Corpus and Paper Parsing}

The initial release covers 1,010,103 publicly available computer science papers with first public release dates up to October 9, 2026. For each paper, we ingest parsed full-text JSON together with the title, abstract, and first public date. All date filters in \sysname operate on this first public date.

\subsection*{Paper Pages}

For each paper, GPT-5.6-Terra reads the parsed full text and generates up to four structured Markdown pages. The \texttt{Problem} page records the research question, background, motivation, limitations of prior work, core challenges, and open problems. The \texttt{Method} page captures the core idea, workflow, architecture, training and inference setup, implementation details, strengths, limitations, and a reproduction checklist. The \texttt{Evaluation} page summarizes the experimental setup, tasks, datasets, metrics, baselines, main results, ablations, mixed findings, and limitations, alongside a \emph{Frontier Signal} section recording emerging directions, unresolved limitations, and follow-up opportunities. When a paper contains explicit mechanistic analysis or theory, an optional \texttt{Mechanism} page records the core principle, formalization, empirical or theoretical support, assumptions, and limitations.

Each page header records the paper type, such as method, benchmark, dataset, system, theory, or survey. All paper types share the same template, and every generated page is validated against required sections before storage. Synthesized pages summarize rather than reproduce source text, while the author-written abstract is stored verbatim and labeled separately so agents can verify claims against original text.

\subsection*{Research Tree Construction}

The research tree organizes papers into three levels: domains, topics, and subtopics. Construction proceeds in two stages using DeepSeek-V4.1-Flash.

\paragraph{Candidate subtopic discovery.}
Each paper is summarized into a compact profile and embedded into a 1,024-dimensional vector using Qwen3-Embedding-8B~\citep{zhang2025qwen3}. A language model first assigns each paper to primary and secondary domains among 20 fixed computer science domains. Within each domain, we build a weighted $k$-nearest-neighbor graph using an HNSW index~\citep{malkov2018efficient} with $k = 128$ and a cosine similarity threshold of $0.4$, and then apply hierarchical Leiden community detection~\citep{traag2019louvain} at resolution $\gamma = 0.4$. Oversized communities are split locally, and small neighboring communities are merged into 3,454 reading batches targeting 256 papers per batch and capped at 320. For each batch, the model reads paper profiles, proposes fine-grained candidate subtopics, and assigns primary and secondary candidates to form initial clusters termed \emph{atoms}. A consolidation pass then reviews candidates per domain in batches of 80 across multiple rounds to merge, rename, and deduplicate overlapping proposals.

\paragraph{Hierarchical partitioning and refinement.}
Within each domain, we build a Ward hierarchical clustering dendrogram~\citep{ward1963hierarchical} over normalized atom centroids. Two dynamic programming cuts partition this dendrogram. The lower cut forms subtopics targeting 20 to 100 papers per leaf, while the upper cut groups subtopics into topics targeting 5 to 15 subtopics per topic. When two merged children have small cosine centroid distance, the lower-cut penalty on oversized leaves is attenuated to avoid splitting cohesive areas.

Next, a language-model regrouping pass processes each topic to name subtopics and propose split, move, or merge edits over atoms. Local validation ensures that every atom stays in exactly one subtopic. Subsequent audits inspect sampled papers alongside nearest sibling subtopics and repair incoherent leaves over up to three rounds. Leaves exceeding 150 papers are split via local Ward clustering and dynamic programming cuts. Leaves with fewer than 8 papers are merged into neighboring subtopics. A final domain-level review refines topic boundaries and standardizes naming.

\subsection*{Paper-Level Routing}

After tree construction, each paper is routed independently through a three-stage pipeline whose first two stages hide prior cluster assignments to prevent anchoring. (1)~In topic shortlisting, DeepSeek-V4.1-Flash uses a shared prompt prefix containing all 20 domain definitions and topic scopes to read each paper's title and abstract and select 1 to 4 candidate topics. (2)~In subtopic selection, papers are grouped by their top-ranked topic, and the model inspects candidate subtopic definitions and representative titles to select one primary subtopic, when applicable, together with any relevant secondary subtopics. (3)~In pairwise adjudication, whenever the selected primary subtopic differs from the paper's previous assignment, blind A/B adjudication selects the better placement without revealing which path is old or new. Cross-domain moves are permitted throughout routing.

\subsection*{Subtopic Pages}

Each subtopic directory stores an overview page \texttt{index.md}, a frontier page \texttt{frontier.md}, and four facet folders separating distinct types of scientific content. \texttt{Problems} compiles canonical pages for recurring research questions, \texttt{Methods} organizes families of algorithmic designs, and \texttt{Resources} catalogs datasets, benchmarks, and tools. \texttt{Mechanisms} captures formalizations, explanatory principles, assumptions, and boundary conditions independently of individual implementations, consolidating evidence across methods to inform theory gaps and contested findings in \texttt{frontier.md}. Because empirical or systems papers do not always contain mechanistic analysis, \texttt{Mechanisms} pages are generated only when supported by member papers; in the initial snapshot, 30.0\% of papers, or 303,135 papers, include a paper-level \texttt{Mechanism} page, and 39.2\% of subtopics, or 7,580 subtopics, contain 48,821 canonical \texttt{Mechanisms} pages.

Candidate concepts are extracted from member papers in batches of 20, consolidated per facet in windows of 80, and synthesized into canonical pages with structural validation and explicit \emph{Source Papers} links. Single-paper concepts are grouped as short entries on shared pages rather than standalone pages, while domain and topic \texttt{index.md} files serve navigation only. Across 20 domains, 1,593 topics, and 19,361 subtopics, the release totals 1,236,921 pages.

\subsection*{Frontier Pages}

Each subtopic contains a \texttt{frontier.md} page summarizing its current state from compressed subtopic knowledge pages, paper-level \emph{Frontier Signal} sections, and programmatic signals. Specifically, we compute 3 to 6 balanced chronological periods aligned to month boundaries, recent 12-month paper shares per page, in-subtopic citation counts, and secondary-paper inflow from other subtopics.

Every frontier page contains four required sections and one optional section. \emph{Snapshot} reports the latest paper date and subtopic coverage, while \emph{Timeline} traces chronological evolution anchored to the computed periods. \emph{Current Frontier Approaches} lists active directions labeled as \emph{rising}, \emph{steady}, or \emph{no recent papers}. \emph{Open Gaps} tracks unresolved challenges categorized as \emph{data}, \emph{evaluation}, \emph{method}, \emph{theory}, \emph{efficiency}, or \emph{deployment}, recording whether each gap is \emph{open} or \emph{partially addressed} alongside its supporting paper count, first-raised paper, and latest paper. When conflicting empirical findings or open debates are present, an optional \emph{Contested or Mixed Results} section summarizes them. Automated validation checks required headings, valid in-subtopic citations, period placement, and gap dates, followed by a deterministic post-processing pass that aligns mismatched gap dates with the corpus release-date table.

\phantomsection
\subsection*{Incremental Updates}
\label{sec:incremental_updates}

New papers enter \sysname on a two-cadence schedule. Daily ingestion and routing append candidate placements to a ledger without modifying the live wiki. Weekly batch runs apply verified updates atomically.

\paragraph{Routing and admission of new papers.}
Each newly published paper is parsed into structured pages and embedded in the same 1,024-dimensional space. Routing then combines a vector path and an LLM path. The vector path retrieves nearest neighbors across the corpus to rank the top five candidate subtopics. For each candidate, it computes two proximity signals adapted from $k$-NN out-of-distribution detection~\citep{sun2022out}: the mean cosine similarity to the three closest member papers and its percentile within that subtopic's internal similarity distribution. In parallel, the LLM path runs the first two stages of the blind router without access to vector scores. If the LLM primary choice lies within the vector top five or shares a topic with the top vector candidate, it is retained. Otherwise, blind pairwise A/B adjudication selects the primary placement, optionally assigns the runner-up as secondary, or rejects both candidates.

Each topic and subtopic carries a lifecycle stage of \emph{emerging}, \emph{growing}, or \emph{mature} based on paper count, publication span, recent share, and internal cohesion. Only high-confidence placements pass directly. These require router and vector agreement, strong semantic fit, and similarity scores exceeding stage-calibrated thresholds, with stricter bounds on \emph{mature} nodes. Medium-confidence placements undergo pairwise A/B verification. Low-confidence or rejected papers enter off-tree candidate pools.

\paragraph{Weekly updates and tree maintenance.}
During weekly settlement, admitted primary papers update affected subtopic pages and \texttt{frontier.md} without moving existing paths or historical papers. Single-paper concepts remain on shared pages and are promoted to standalone pages once supported by at least two papers. Secondary placements serve only as cross-domain references and never trigger node creation or splitting.

Off-tree candidate pools are clustered weekly with average-linkage hierarchical clustering. A cluster becomes a new node when it meets minimum size, matches corpus-calibrated geometric cohesion measured by centroid radius and mean pairwise cosine similarity, and passes language-model deduplication against siblings. Subtopic-pool clusters create new subtopics under their parent topic. Domain-level clusters create new \emph{emerging} topics initialized with a single subtopic.

Oversized active nodes are maintained locally without global reclustering. Local Ward clustering tests whether member embeddings divide into $k \ge 2$ cohesive sub-branches. Vector-validated splits undergo language-model confirmation, naming, and scope definition, with redirects preserving prior paths. Before materializing a new branch, its centroid is compared with existing siblings. Overlapping branches confirmed as equivalent are absorbed into the sibling; otherwise, the branch enters the \emph{emerging} stage. Periodically, \emph{emerging} nodes are checked for drift or stagnation and merged into overlapping siblings upon confirmation, whereas \emph{mature} nodes are protected from forced merging.

\phantomsection
\subsection*{System Architecture}
\label{sec:architecture}

\sysname uses a three-layer read-only architecture. The data and index layer stores the published Markdown snapshot, paper routing tables, first public date table, original abstracts, and a versioned index supporting BM25 retrieval~\citep{robertson2009probabilistic} and paper-to-cluster mappings. The service layer exposes a stateless read-only HTTP API behind a rate-limited public gateway, implementing the six commands \texttt{read}, \texttt{search wiki}, \texttt{search paper}, \texttt{select}, \texttt{related}, and \texttt{meta} with deterministic ordering, offset pagination, and bounded character budgets. The application layer provides the \texttt{fs} CLI package, the \texttt{fs-cli} agent skill, and a web portal with documentation.

\phantomsection
\subsection*{Evaluation Protocols}
\label{sec:eval_protocols}

\paragraph{Benchmarks and experimental controls.}
We evaluate \sysname across four public benchmarks spanning three research workflows. In the controlled comparison, \textbf{Agent + \sysname} and \textbf{Agent + Web Search \& Fetch} both run the \texttt{pi} coding agent~\citep{pi_agent} with DeepSeek-V4.1-Flash~\citep{xu2026deepseek}, version \texttt{DeepSeek-V4.1-Flash-1017}, at high reasoning effort and identical prompts. \textbf{Agent + \sysname} disables external network access and exposes only the \texttt{fs} CLI and skill. \textbf{Agent + Web Search \& Fetch} provides DeepSeek's Search and Fetch API~\citep{deepseeksearch}. Three external baseline systems are evaluated through their standard interfaces: Google AI Studio running Gemini-3.8-Flash~\citep{google2026gemini38flash} with medium thinking and Google Search; alphaXiv~\citep{alphaxiv} running DeepSeek-V4.1-Flash with web search, whose exact model version is not specified by the provider; and Asta~\citep{asta} using paper-finding mode on RealScholarQuery and Deep Search elsewhere.

All evaluations run inside isolated containers, and scoring is performed offline after each run completes. Paper-search tasks enforce each query's publication-date cutoff during retrieval (for example, before October 1, 2024 on RealScholarQuery) and during post-hoc evaluation. IdeaScientist routes each query through a dedicated filtering proxy that excludes the target source paper from tool outputs. The four benchmarks report:
\begin{itemize}[nosep,leftmargin=*]
  \item \textbf{Paper search.} Macro-averaged per-question recall (0--1) on 400 questions from the AutoResearchBench Wide Research subset~\citep{xiong2026autoresearchbench} and 50 questions from RealScholarQuery~\citep{he2025pasa}.
  \item \textbf{Report generation.} LLM-judged rubric score and citation recall (0--100) on the 100 computer science questions of ScholarQABench~\citep{asai2026openscholar}. Asta failed on 63 questions; its reported scores cover the remaining 37 completed questions.
  \item \textbf{Idea proposal.} Overall score (mean of novelty and quality) and average novelty score (both 0--100) on 240 questions from IdeaScientist~\citep{liu2026ideascientist}.
\end{itemize}

\paragraph{Human-calibrated relevance re-evaluation.}
Because existing search benchmarks can omit valid papers, we evaluate all unannotated candidates returned by the five systems on AutoResearchBench (400 questions) and RealScholarQuery (50 questions) using a two-stage protocol. First, for each query and candidate paper, a language model decomposes the query into verifiable criteria and selects relevant full-text sections from parsed source papers~\citep{qian2026deepxiv} independent of \sysname. Candidates violating the query's publication-date cutoff are rejected programmatically. Second, three frontier models, Claude-Opus-5.5~\citep{anthropic2026claudeopus55}, Gemini-4-Neon~\citep{google2026gemini4neon}, and GPT-6.2-Sol~\citep{openai2026gpt62sol}, independently issue binary relevance judgments from the title, abstract, publication date, and selected sections. A candidate is accepted under 2-of-3 majority voting. Prior to full-scale evaluation, we calibrate this panel against 11 human annotators on 60 unannotated candidates (40 from AutoResearchBench and 20 from RealScholarQuery). Following standard pooling practice, for each query we construct a single shared pooled ground truth combining the original ground truth with the union of 2-of-3 validated unannotated candidates returned by any of the five systems ($G_{\mathrm{pool}}(q) = G_{\mathrm{orig}}(q) \cup \bigcup_{s} N_s(q)$), and evaluate every system against this shared ground truth using macro-averaged precision, recall, F1, and intersection over union ($\mathrm{IoU} = |P \cap G| / |P \cup G|$).

\paragraph{Trajectory analysis and one-hop expansion.}
Trajectory analyses cover the same controlled paper-search runs restricted to strict pairs: 400 AutoResearchBench questions and 50 RealScholarQuery questions. A target paper counts as \emph{seen} once its identifier appears in any tool output. First-appearance attribution assigns each target to the tool category where its identifier first appears. Unlike per-question averages in Extended Data Table~\ref{tab:main_results}, trajectory shares in Fig.~\ref{fig:trajectories} are micro-averaged across all target papers. Offline subtopic-coverage measurements on RealScholarQuery evaluate three routes independently at a budget of 10 subtopics each: top-down \texttt{select}, bottom-up mapping from \texttt{search paper} hits to primary subtopics, and \texttt{search wiki}. We also measure the union across all three routes, which averages 25.2 distinct subtopics per query. For one-hop \texttt{fs related} recall expansion, we seed from the final papers returned by \textbf{Agent + \sysname} under identical publication-date cutoffs. Neighbors linked by shared concept clusters (\emph{Problems}, \emph{Methods}, \emph{Resources}, and \emph{Mechanisms}) are ranked by shared cluster count and then by cluster specificity ($\sum_{c} 1/|c|$ with deterministic ID tie-breaking). We append the top-$K$ new candidates ($K \in \{5, 10, 15, 20, 30\}$) and evaluate macro recall against the original ground truth.

\FloatBarrier
\phantomsection
\section*{Extended Data}
\label{sec:extended_data}
\captionsetup[table]{name=Extended Data Table}

Extended Data Tables~\ref{tab:main_results}--\ref{tab:related_expansion} list the exact values for the main benchmark comparison, paper-search re-evaluation, and one-hop recall expansion, respectively.

\begin{table}[ht]
\centering
\footnotesize
\setlength{\tabcolsep}{4pt}
\begin{tabular*}{\linewidth}{@{\extracolsep{\fill}}lcccccc@{}}
\toprule
 & \multicolumn{2}{c}{\textbf{Paper Search}} & \multicolumn{2}{c}{\textbf{Report Generation}} & \multicolumn{2}{c}{\textbf{Idea Proposal}} \\
\cmidrule(lr){2-3} \cmidrule(lr){4-5} \cmidrule(lr){6-7}
\textbf{System} & \makecell{\textbf{AutoResearch-}\\\textbf{Bench}} & \makecell{\textbf{RealScholar-}\\\textbf{Query}} & \textbf{ScholarQA} & \textbf{ScholarQA} & \textbf{IdeaScientist} & \textbf{IdeaScientist} \\
 & (Recall) & (Recall) & (Rubric) & (Cit.\ Recall) & (Overall) & (Novelty avg) \\
\midrule
Asta & 0.128 & 0.215 & 67.0$^{\ast}$ & 44.6$^{\ast}$ & 47.0 & 24.9 \\
Google AI Studio & 0.169 & 0.415 & 67.9 & 25.8 & 66.1 & 47.5 \\
alphaXiv & 0.240 & 0.413 & 65.8 & 41.7 & 72.5 & 56.8 \\
Agent + Web Search \& Fetch & 0.369 & 0.480 & 70.6 & 48.2 & 72.3 & 56.0 \\
\textbf{Agent + \sysname} & \textbf{0.446} & \textbf{0.600} & \textbf{70.7} & \textbf{52.4} & \textbf{73.5} & \textbf{58.1} \\
\bottomrule
\end{tabular*}
\caption{Evaluation results across paper search, report generation, and idea proposal. Paper search reports recall (0--1). ScholarQABench reports LLM-judged rubric score and citation recall (0--100). IdeaScientist reports the overall score (mean of novelty and quality) and average novelty score (both 0--100). $^{\ast}$Asta failed on 63 of the 100 ScholarQABench questions; its scores are computed on the remaining 37 questions.}
\label{tab:main_results}
\end{table}

\begin{table}[ht]
\centering
\footnotesize
\setlength{\tabcolsep}{3.5pt}
\begin{tabular*}{\linewidth}{@{\extracolsep{\fill}}lrrrrrrrrr@{}}
\toprule
 & & \multicolumn{4}{c}{\textbf{Original Ground Truth (\%)}} & \multicolumn{4}{c}{\textbf{Pooled Ground Truth, 2-of-3 (\%)}} \\
\cmidrule(lr){3-6} \cmidrule(lr){7-10}
\textbf{System} & \makecell[r]{\textbf{Avg.}\\\textbf{Papers}} & \textbf{P} & \textbf{R} & \textbf{F1} & \textbf{IoU} & \textbf{P} & \textbf{R} & \textbf{F1} & \textbf{IoU} \\
\midrule
\multicolumn{10}{@{}l}{\emph{AutoResearchBench Wide Research (400 questions)}} \\
Asta & 4.67 & 20.22 & 12.80 & 12.84 & 8.03 & 66.78 & 12.71 & 18.39 & 11.26 \\
Google AI Studio & 4.01 & 32.75 & 16.88 & 20.42 & 13.09 & \textbf{88.26} & 14.01 & 22.73 & 13.66 \\
alphaXiv & 7.20 & 32.07 & 24.00 & 24.80 & 16.09 & 85.16 & 19.94 & 30.34 & 18.95 \\
Agent + Web Search \& Fetch & 15.22 & 26.30 & 36.86 & 27.41 & 17.38 & 85.23 & 39.25 & 51.06 & 35.88 \\
\textbf{Agent + \sysname} & 30.70 & 17.52 & \textbf{44.56} & 22.50 & 13.71 & 76.81 & \textbf{63.37} & \textbf{66.75} & \textbf{52.42} \\
\midrule
\multicolumn{10}{@{}l}{\emph{RealScholarQuery (50 questions)}} \\
Asta & 8.60 & 27.11 & 21.53 & 20.50 & 12.43 & 49.43 & 15.66 & 20.00 & 11.77 \\
Google AI Studio & 12.66 & 40.66 & 41.48 & 36.36 & 24.14 & \textbf{83.66} & 34.05 & 44.13 & 29.69 \\
alphaXiv & 19.98 & 29.56 & 41.30 & 30.42 & 19.51 & 66.50 & 37.18 & 42.70 & 28.22 \\
Agent + Web Search \& Fetch & 20.42 & 33.31 & 48.04 & 35.08 & 23.07 & 81.20 & 44.91 & 53.87 & 38.41 \\
\textbf{Agent + \sysname} & 42.96 & 23.96 & \textbf{60.02} & 30.87 & 20.04 & 70.76 & \textbf{69.77} & \textbf{65.85} & \textbf{51.83} \\
\bottomrule
\end{tabular*}
\caption{Paper-search evaluation under original and shared pooled union ground truth after three-model re-evaluation (2-of-3 consensus). Unannotated candidates are judged over parsed full-text sections~\citep{qian2026deepxiv} independent of \sysname by Claude-Opus-5.5~\citep{anthropic2026claudeopus55}, Gemini-4-Neon~\citep{google2026gemini4neon}, and GPT-6.2-Sol~\citep{openai2026gpt62sol}. Right-hand metrics use the shared union of original ground truth and 2-of-3 validated candidates across all five systems (Avg.\ $|G_{\mathrm{pool}}| = 37.80$ on AutoResearchBench and $46.28$ on RealScholarQuery). Under unanimous 3-of-3 voting, \textbf{Agent + \sysname} reaches 45.96\% versus 34.74\% IoU for \textbf{Agent + Web Search \& Fetch} on AutoResearchBench and 47.46\% versus 37.07\% on RealScholarQuery. Columns report precision (P), recall (R), F1, and the primary metric intersection over union (IoU, $|P \cap G| / |P \cup G|$), all macro-averaged per query.}
\label{tab:rejudge}
\end{table}

\begin{table}[ht]
\centering
\footnotesize
\begin{tabular}{@{}lrrrrr@{}}
\toprule
\textbf{Setting / Top-$K$} & \textbf{Recall (\%)} & \textbf{$\Delta$Recall (pp)} & \textbf{Avg.\ Papers} & \textbf{+GT Hits} & \textbf{Hit Questions} \\
\midrule
\multicolumn{6}{@{}l}{\emph{AutoResearchBench Wide Research (400 questions)}} \\
Base ($K=0$) & 44.56 & 0.00 & 30.70 & 0 & 0 (0.0\%) \\
+ \texttt{related} Top-5 & 46.21 & +1.65 & 35.67 & 59 & 50 (12.5\%) \\
+ \texttt{related} Top-10 & 47.45 & +2.89 & 40.55 & 102 & 80 (20.0\%) \\
+ \texttt{related} Top-15 & 48.54 & +3.97 & 45.35 & 137 & 101 (25.3\%) \\
+ \texttt{related} Top-20 & 49.33 & +4.77 & 50.12 & 167 & 116 (29.0\%) \\
+ \texttt{related} Top-30 & \textbf{50.58} & \textbf{+6.02} & 59.54 & \textbf{213} & \textbf{140 (35.0\%)} \\
\midrule
\multicolumn{6}{@{}l}{\emph{RealScholarQuery (50 questions)}} \\
Base ($K=0$) & 60.02 & 0.00 & 42.96 & 0 & 0 (0.0\%) \\
+ \texttt{related} Top-5 & 60.48 & +0.46 & 47.96 & 6 & 6 (12.0\%) \\
+ \texttt{related} Top-10 & 61.48 & +1.46 & 52.96 & 16 & 9 (18.0\%) \\
+ \texttt{related} Top-15 & 61.64 & +1.63 & 57.96 & 20 & 11 (22.0\%) \\
+ \texttt{related} Top-20 & 62.03 & +2.01 & 62.96 & 24 & 13 (26.0\%) \\
+ \texttt{related} Top-30 & \textbf{63.40} & \textbf{+3.38} & 72.96 & \textbf{32} & \textbf{17 (34.0\%)} \\
\bottomrule
\end{tabular}
\caption{One-hop recall expansion with \texttt{fs related} over final \textbf{Agent + \sysname} outputs. All values are evaluated strictly against original benchmark ground truth with identical publication-date filters. $\Delta$Recall is in percentage points (pp); additional ground-truth (GT) hits and hit questions are cumulative.}
\label{tab:related_expansion}
\end{table}

\end{document}